%% file: hicss.tex
\documentclass[10pt]{article}
\input{hicss-packages.tex}
\usepackage[ruled,vlined]{algorithm2e}
\usepackage{amsmath,amssymb,amsfonts}
\usepackage{graphicx}
\usepackage{textcomp}
\usepackage[utf8]{inputenc}
\usepackage{array}
\usepackage{tabularx}
\usepackage{verbatim}
\usepackage{booktabs}
\usepackage{hyperref}
\usepackage{multirow}
\usepackage{enumitem}
\usepackage{mathtools}
\usepackage[table]{xcolor}
\usepackage{subcaption}
\usepackage[ruled,vlined]{algorithm2e}

\title{Carbon-Aware Load Shifting Across Multiple Buses: \\ Increasing Accuracy and Impact through Validity-Constrained Shifting}

\author{Angelina Lesniak \\
 University of Wisconsin-Madison \\
 {\underline{alesniak2@wisc.edu}} \\ \\
  \\ \And
 Noah Rhodes \\
Los Alamos National Laboratory \\
 {\underline{nrhodes@lanl.gov} } \\ \\
 \\ \And
 Line Roald \\
 University of Wisconsin-Madison \\
 {\underline{roald@wisc.edu} } \\ \\
 \\ }

\date{}

\begin{document}
\maketitle
\begin{abstract}
% As electricity grids bring online increasing amounts of renewable generation, flexible electric loads offer a promising opportunity to reduce emissions by shifting electricity consumption toward low-carbon times and locations. Locational Marginal Carbon Emissions (LMCEs) are the appropriate carbon signal for guiding such decisions, but are only valid within a limited range of load changes where the optimal power flow basis remains unchanged. Respecting this validity range restricts the practical applicability of load shifting, but is essential for reliable carbon accounting, yet no existing framework incorporates these limits into multi-actor load-shifting decisions. In this work, we formulate a multi-bus load-shifting optimization that maximizes emissions reductions using LMCE signals, and derive a multi-bus validity region enforced as linear constraints directly within the optimization.

%As electricity grids integrate increasing renewable generation, 
An increasing number of flexible electric loads are interested in reducing their carbon footprint through carbon-aware load shifting. A frequently used carbon emission metric is Locational Marginal Carbon Emissions (LMCEs).
However, since LMCEs are a local sensitivity metric, load shifts may be ineffective or counterproductive when they are too large, making it useful to know the validity range of the LMCE, i.e. the range of load shifts for which the LMCE value remains constant.
%Existing validity methods define LMCE reliability through optimal power flow (OPF) basis preservation, terminating at the first basis pivot even when the underlying emissions signal remains unchanged. 
%This is a conservative solution that is particularly restrictive for simultaneous multi-node shifting, where validity depends fundamentally on perturbation direction in load space. 
%While there exist a prior method to define the LMCE validity region, this methods considers load changes only at a single node and leads to a conservative estimate of the validity range. Specifically, the LMCE range was defined as the load change for which a new constraint became binding in the optimal power flow solution, even when the underlying emissions signal remains unchanged. 
% Prior work to define the LMCE validity range considers load changes only at a single node and defines the LMCE validity range as the amount of load change until a new constraint becomes binding in the optimal power flow (OPF) solution (i.e., terminating at the first basis pivot), even when the LMCE value remains unchanged. 
Prior work defining the LMCE validity range only considers single-node load shifts, and terminates at the first change in the set of binding power flow constraints (i.e., terminating at the first basis pivot), even when the LMCE value itself remains unchanged.
In this paper, we first improve the LMCE validity calculation to consider multi-node load perturbations, giving rise to a validity region rather than a validity range, and use an iterative procedure that extends the LMCE validity region beyond the first basis pivot if the LMCE does not change. % traverses successive OPF basis regions whenever the LMCE vector remains invariant. 
Next, we demonstrate the practical value of LMCE validity regions by embedding them as constraints in a spatio-temporal load-shifting optimization problem.  %guaranteeing prediction accuracy while maximizing emissions reductions. 
In a year-long load-shifting case study on the RTS-GMLC system, we demonstrate the practical importance of considering LMCE validity regions that are accurate, yet not overly conservative. 
% The proposed iterative method achieves 11–14\% greater annual emissions reductions than the more conservative approach based only on OPF basis pivots (corresponding to 32–58 kt $CO_2$ per year), outperforming it on over 93\% of operating days.
% The proposed iterative method achieves 26--35 kt CO$_2$ (11--14\%) more in annual emissions reductions than the more conservative approach based only on OPF basis pivots, outperforming it on over 93\% of operating days.
% Further, the proposed approach achieves a negligible prediction error below 0.015\%. By contrast, unconstrained load shifting (which ignores validity regions entirely) incurs prediction errors of 50–69\% of reported reductions, rendering its apparent emissions savings largely unreliable. 
While unconstrained load shifting, which ignores validity regions entirely, can achieve larger nominal emissions reductions, it incurs prediction errors of 47--69\% of reported savings, rendering its apparent benefits largely unreliable.
By contrast, the proposed iterative method achieves 26--35 kt CO$_2$ (11--14\%) more in annual emissions reductions than the more conservative approach based only on OPF basis pivots, outperforming it on over 93\% of operating days, while maintaining a negligible prediction error below 0.015\%.
%These results establish the need to LMCE invariance, rather than OPF basis invariance, as a more effective foundation for reliable carbon-aware load shifting.

% In a year-long case study on the RTS-GMLC system, the proposed method achieves 12.2\% greater annual emissions reductions than conventional basis-preserving validity regions, outperforming the analytical approach on 94.8\% of operating days. 
%These results establish LMCE invariance, rather than OPF basis invariance, as a more effective foundation for reliable carbon-aware load shifting.

\end{abstract}

\subsubsection*{Keywords:}

Locational marginal emissions, load shifting, carbon-aware optimization.

\section{Introduction}

% As climate change concerns grow, electricity consumers are increasingly interested in tracking emissions from power use, a major share of total emissions \cite{IPCC2023}. Flexible electric loads offer an opportunity to reduce these emissions by shifting their electricity consumption across time and location to align with low-emission generation. However, increasing penetration of renewables makes emissions highly dependent on time and location, making them difficult to predict \cite{GRAFFZIVIN2014248}, while price-based operations often fail to reduce emissions \cite{Gorka2025}. This motivates the use of carbon signals, metrics that capture the time and spatial footprint of electricity, to enable emission-aware load shifting in applications such as chemical processes, cloud computing, and electrolyzers \cite{kelley2019,Sukprasert_2024,fleschutz2021,zhang2020}.

%As climate change concerns grow, electricity consumers are increasingly interested in tracking emissions from power use, 
Emissions from electricity generation constitute a major share of total greenhouse gas emissions \cite{IPCC2023}. However, increasing renewable penetration makes the emissions impact of electricity consumption highly time and location dependent \cite{GRAFFZIVIN2014248}, providing an opportunity for flexible electric loads to reduce emissions by shifting electricity consumption across time and location to align with low-emission generation. 
%However, increasing renewable penetration makes the emissions impact of electricity consumption highly time and location dependent \cite{GRAFFZIVIN2014248}, while price-based operations often fail to reduce emissions \cite{Gorka2025,jiang2025}. 
%This motivates the use of 
To guide emission-aware load shifting efforts, consumers leverage carbon signals, metrics that capture the temporal and spatial emissions intensity of electricity consumption. Example applications include industrial processes \cite{kelley2019}, cloud computing workloads \cite{sukprasert2024}, electrolyzers \cite{zhang2020}, and demand-side flexibility in distribution networks using locational marginal emissions signals \cite{park2023}.

Multiple methods have been proposed for designing accurate and effective carbon signals \cite{li2024}. The most widely used metric is Average Carbon Emissions (ACE), which is endorsed by the Greenhouse Gas Protocol and is widely available  ~\cite{Sotos2015Scope2}. However, as a locationally aggregated, backward-looking measure, ACE often misrepresents the emissions impact of demand changes (e.g. load shifting)~\cite{sukprasert2024, hawkes2010,siler2012, gorka2024}. For load-shifting applications, a more appropriate signal is Locational Marginal Carbon Emissions (LMCEs), which provide nodal-level resolution.
LMCEs quantify the sensitivity of a power system's emissions to a change in load at a target bus (node), capturing the re-dispatch caused by marginal changes in load~\cite{rudkevich2011,ruiz2010}. Analogous to Locational Marginal Prices (LMPs), they quantify the emissions impact of a marginal load change rather than its economic cost and can be negative when added load relieves congestion and allows substitution toward lower-emission generation. Additional advances have expanded LMCE methodology, including dynamic formulations \cite{valenzuela2023}, distribution-level extensions \cite{park2023}, and practical load-shifting applications \cite{lindberg2022}. A comparative analysis of carbon intensity signals \cite{gorka2024} suggests that LMCE is the most effective metric to achieve short-term reductions in carbon emissions from grid operations.

% Because LMCEs are local sensitivity factors, they are only valid over a limited range of load changes for which the underlying Optimal Power Flow (OPF) basis remains sufficiently unchanged. Beyond this range, LMCE-guided decisions may produce substantial prediction errors, causing realized emissions impacts to differ from the predicted savings. Prior work~\cite{nilges2025} derived LMCE validity ranges based on OPF basis preservation and showed that these ranges are often small, particularly under congestion. While this represents an important step toward operational LMCE-based load shifting, the resulting validity limits can severely restrict the reliability and applicability of coordinated carbon-aware decisions.

Because LMCEs are local sensitivity factors, they are only reliable for sufficiently small load changes, which we refer to as the \emph{LMCE validity region}. %beyond which the emissions impact of additional load may change . 
Outside this region, LMCE-guided load-shifting decisions may produce substantial prediction errors, causing realized emissions impacts to differ from predicted emissions savings \cite{lindberg2022}.
For practical load shifting applications, it is therefore valuable to assess \emph{how large} the LMCE validity range is, answering the question of ``how much load can we shift before the LMCE metric loses its accuracy,'' since ignoring this range trades accounting reliability for larger nominal shifts.
% Prior work \cite{nilges2025} addressed this question using sensitivity analysis of the optimal power flow (OPF) solution. Specifically, \cite{nilges2025} defines the LMCE validity range for load perturbations at an individual bus as the amount of change that is possible before the set of binding constraints at the optimal solution (i.e. the OPF basis) changes. They further showed that the validity ranges are often small, particularly under congestion, which suggests that the practical value of LMCE-guided load shifting may be small. 
Prior work \cite{nilges2025} addressed this question using sensitivity analysis of the optimal power flow (OPF) solution. Specifically, \cite{nilges2025} defines the LMCE validity range for load perturbations at an individual bus as the amount of change that is possible before the set of binding constraints at the optimal solution (i.e. the OPF basis) changes. They report generally small validity ranges, with substantially larger values occurring under certain operating conditions. This variation makes it important to identify their full extent.
While the method in \cite{nilges2025} represents important progress in defining the LMCE validity region, it has two important shortcomings. First, it derives validity ranges only for single-bus load perturbations despite the fact that many practical demand-side flexibility applications involve multiple flexible loads, such as industrial processes, data centers, or electrolyzer fleets, adjusting their demand simultaneously across different locations in the network~\cite{sukprasert2024,zhang2020,lindberg2022}. The LMCE validity region fundamentally changes when multiple loads shift simultaneously, and simultaneous shifts cannot be accurately represented through independent single-bus validity limits. Consequently, LMCE-guided load shifting across multiple buses requires \emph{validity regions} defined over joint load perturbations, rather than \emph{validity ranges} defined for a single bus load perturbation.

% However, extending validity analysis to this directional setting reveals an additional practical challenge. Existing analytical validity methods define LMCE validity through OPF basis preservation \cite{nilges2025}, terminating validity at the first basis pivot even when the LMCE signal itself remains unchanged. While this may be modestly conservative in some single-bus settings, we show that it becomes particularly restrictive for multi-bus load shifting, where directional analytical validity regions can become
% extremely small. In practice, LMCE values may remain invariant across basis pivots when successive marginal generators have near identical emissions rates, as commonly occurs during periods of high renewable generation. Premature termination of directional boundaries can therefore substantially underestimate the true region of reliable LMCE invariance, unnecessarily restricting coordinated carbon-aware decisions.
%However, extending validity analysis to the directional multi-bus setting reveals an additional challenge. 
Second, \cite{nilges2025} defines LMCE validity only based on changes in the OPF basis, i.e. it terminates the validity range as soon as the basis changes. % at the first basis pivot (i.e. the first time we observe a change in the binding constraints at the optimal solution). 
This definition is motivated by the fact that a basis change can cause the marginal generators to change, and thus cause a change in the LMCE value. 
However, LMCE values can remain unchanged despite changes in the OPF basis when multiple generators have identical emissions rates, a situation that frequently arises during periods of high renewable generation. Consequently, a change in the basis does not necessarily imply that the LMCE changes. %While this distinction may have limited impact in some single-bus settings, we show that
We observe that the practical effect of this distinction is particularly consequential for load shifting across multiple buses, where validity regions can become overly restrictive. As a result, analytical methods may substantially underestimate the true LMCE validity region and unnecessarily constrain carbon-aware load shifting.

% To address this limitation, we develop iterative directional validity regions that extend beyond conservative analytical limits by explicitly checking LMCE invariance across basis pivots. The resulting framework recovers substantially larger reliable coordination spaces while preserving prediction accuracy for coordinated LMCE-guided load shifting decisions.

To address the above limitations, we derive an improved method to compute LMCE validity regions for multi-bus load perturbations and propose an iterative procedure to extend the LMCE validity region beyond the first basis pivot if the LMCE does not change. Further, we demonstrate how LMCE validity regions may be integrated in a practical carbon-aware load shifting application.

%we develop iterative directional validity regions that extend analytical limits by checking LMCE invariance across basis pivots. The resulting framework recovers substantially larger coordination spaces while preserving prediction accuracy for coordinated LMCE-guided load shifting decisions.

\subsection{Contributions}

% This paper develops and tests a framework for operationally reliable coordinated LMCE-guided load shifting using iterative multi-bus validity regions.

% First, we develop a validity analysis framework for coordinated LMCE-guided load shifting. We extend existing single-bus validity analysis to coordinated multi-bus load shifts through directional validity regions that account for perturbation direction in load space. We further show that purely analytical validity methods are overly conservative because they terminate at basis pivots even when LMCE values remain unchanged. To address this limitation, we introduce an iterative validity method that identifies non-consequential basis pivots and recovers larger regions of LMCE invariance.

% Second, we incorporate these validity regions directly into a coordinated LMCE-guided spatio-temporal load shifting optimization. By enforcing validity constraints within the optimization, we obtain load-shifting decisions that preserve prediction accuracy while maximizing emissions reductions. Through a case study, we demonstrate that the proposed iterative validity regions enable substantially greater realized emissions reductions than conventional analytical validity regions without sacrificing accuracy.

This paper develops and tests a framework for operationally reliable, simultaneous LMCE-guided load shifting using extended multi-bus validity regions. 
The contributions are:

\begin{enumerate}
    \item \textbf{Multi-dimensional validity regions for coordinated load shifting.} We propose a method to derive analytical LMCE validity regions for simultaneous load shifting across multiple buses, where each analytical LMCE validity region takes the shape of a polytope in the load shifting space (as opposed to a one-dimensional validity range for individual buses in \cite{nilges2025}). We then introduce an iterative method that identifies non-consequential basis pivots to recover larger LMCE validity regions than purely analytical approaches. These extended regions are defined as the union of multiple polytopes.

    \item \textbf{Validity-constrained optimized load shifting.}
    We incorporate the LMCE validity regions directly into a spatio-temporal 
    load-shifting optimization, using a convex hull approximation of the LMCE validity region to obtain a convex set of constraints. We demonstrate through a case study that validity-constrained load shifting yields decisions that preserve prediction accuracy while maximizing emissions reductions.
\end{enumerate}

\section{LMCE Validity Region Computation}
\label{sec:LMCE_validity_range_comp}

% In this section, we present a unified framework for computing LMCE validity ranges based on LMCE invariance rather than OPF basis invariance. We derive validity ranges for general multi-bus load shifts and introduce a iterative procedure that extends the conservative analytical range to the true LMCE-invariant range. 
In this section, we propose a method to compute LMCE validity regions.  %based on LMCE invariance rather than OPF basis invariance, 
We build upon the method in \cite{nilges2025}, but evolve it to derive regions for simultaneous multi-node load shifts (as opposed to ranges for individual nodes) and propose a new iterative procedure that yields larger validity regions. % that identifies additional operating space beyond analytical basis transitions.
Note that our formulation is based on a standard DC OPF formulation. While other OPF formulations (including, e.g., AC power flow constraints or unit commitment variables) could be theoretically interesting to consider, most carbon-aware load shifting seeks to impact the dispatch of generation in the real-time electricity market clearing. This setting is most accurately reflected by a DC OPF formulation. 

% The single-bus analytical method of~\cite{nilges2025} emerges as the special case in which the shift direction is a unit vector and iteration terminates at the first basis pivot.

\subsection{LMCE Computation}
\label{sec:lmce}
To frame our discussion of LMCE validity regions, we first describe how LMCE values are computed for a given operating point.

\paragraph{Optimal Power Flow Formulation}

We start from a standard DC-OPF formulation, which minimizes generation cost subject to power balance, generator capacity, line flow limit, and reference angle constraints:
\vspace{-0.7em}
\begin{equation}
\begin{aligned}
    \min_{P,\theta} \quad & c^\top P \\
    \text{s.t.} \quad 
    & J_P P + \Psi\theta = D, \quad \underline{P} \leq P \leq \overline{P}, \\
    & {-\Omega} \leq \Phi\theta \leq \Omega, \quad \theta_{\mathrm{ref}} = 0.
\end{aligned}
\label{eq:dcopf}
\end{equation}

Here, $G$ and $N$ denote the sets of generators and nodes. The variables $P \in \mathbb{R}^{|G|}$ and $\theta \in \mathbb{R}^{|N|}$ are the generator dispatch and voltage angles, $J_P$ is the generator-to-bus incidence matrix, $\Psi$ is the bus susceptance matrix, $\Phi$ maps angles to line flows, and $D$ is the demand vector. 
For the basis sensitivity analysis, we convert~\eqref{eq:dcopf} to standard equality form by introducing slack variables for the generator and line inequalities. Solving this slack-transformed formulation via the simplex method yields a partition of the variables into \emph{basic variables} that are between their bounds at the optimum and \emph{non-basic variables} that are at their minimum or maximum bounds~\cite{bertsimas_tsitsiklis}.
% We solve~\eqref{eq:dcopf} via a simplex method, which represents the solution in terms of \emph{basic variables} that are in between their bounds at the optimum and \emph{non-basic variables} that are at their minimum or maximum bounds~\cite{bertsimas_tsitsiklis}. 
The active constraints at the optimum (i.e. all equality constraints and inequality constraints whose slack variables are zero) define a square and invertible basis matrix $B^\star$, which governs how the solution, and in particular the value of the basic variables, respond to perturbations in $D$. Specifically, the optimal values of the basic variables $x_B$, including generator outputs, voltage angles, and slack variables not at a bound, are given by $x_B = (B^\star)^{-1} b^\star$, where $b^\star$ is the set of rows of the right-hand side vector associated with the active constraints.
%are given by $x_B = (B^\star)^{-1} b^\star$, where $b^\star$ is the right-hand side of the active constraints described in~\eqref{eq:dcopf} evaluated at the optimum.

\paragraph{LMCE Computation} %LMCEs quantify the sensitivity of total system emissions to a marginal increase in load at a target bus. Physically, this corresponds to finding the change in generation required to balance an additional 1~MW of load, assuming the active constraints remain the same.
LMCEs quantify the sensitivity of total system emissions to a marginal load increase at a target bus. Physically, this corresponds to the change in generation required to balance an additional 1~MW of load while the active constraints remain unchanged.

To compute the LMCE at node $n \in N$, we represent the 1~MW demand increase as a perturbation to the right-hand side of the active constraints. Specifically, we define a perturbation vector $r \in \mathbb{R}^{m}$, where $m$ is the number of 
active constraints at the optimum (equivalently, the number of basic 
variables), with a single nonzero entry of 1 in the row corresponding to the power-balance constraint at node $n$, and zero elsewhere. Since non-basic variables are at their bounds, only the basic variables adjust to maintain feasibility. Their response is obtained by solving
\begin{equation}
    B^\star \Delta x_B = r \implies \Delta x_B = (B^\star)^{-1} r,
    \label{eq:basis_solve}
\end{equation}
where $\Delta x_B = (\Delta P_B,\, \Delta\theta_B,\, \Delta s_B)^\top$ 
collects the changes in basic generator outputs, voltage angles, and slack variables per 1~MW increase in demand at node $n$. The corresponding change in generator dispatch is extracted via
\begin{equation}
    \frac{\partial P}{\partial D_n} = S_P \,\Delta x_B,
    \label{eq:gen_sensitivity}
\end{equation}
%
% where $S_P \in \{0,1\}^{|G| \times |x|}$ is a selection matrix that extracts the generator-output components of $\Delta x_B$, with one row per generator and a single nonzero entry in each row corresponding to the position of that generator in the basis-variable vector. 
where $S_P \in \{0,1\}^{|G| \times |x_B|}$ is a selection matrix that extracts the generator-output components of $\Delta x_B$, with one row per generator and at most one nonzero entry in each row at the column corresponding to that generator's position in $x_B$. The LMCE at bus $n$ is then the inner product of this dispatch response with the vector of generator emission rates $e \in \mathbb{R}^{|G|}$ (tCO$_2$/MWh):
\begin{equation}
    \mathrm{LMCE}_n = \frac{\partial E}{\partial D_n} 
    = e^\top \frac{\partial P}{\partial D_n} = e^\top S_P \,\Delta x_B,
    \label{eq:lmce}
\end{equation}
where $E$ is the total system emissions.

\subsection{LMCE Validity Regions}
Given the LMCE at a specific operating point, we derive the LMCE validity region, defined as the set of simultaneous load shifts for which the LMCE values remain unchanged. 
%In practice, multiple flexible loads such as industrial processes, data centers, or electrolyzer fleets may adjust their demand simultaneously across different locations in the network. 
We consider a set of flexible nodes $\mathcal{F}\subseteq N$, where $N$ is the set of all nodes in the network. The vector $\Delta D \in \mathbb{R}^{|\mathcal{F}|}$ represents the joint load shift, where $\Delta D_n$ denotes the change in demand at node $n\in\mathcal{F}$, with positive values corresponding to demand increases and negative values corresponding to demand reductions. For example, with two flexible nodes $\mathcal{F} = \{n_1, n_2\}$, the vector $\Delta D = (+50, -50)$ MW represents a 50 MW load increase at $n_1$ and a simultaneous 50 MW reduction at $n_2$. We seek to characterize all joint load shifts $\Delta D$ for which the LMCE values remain unchanged, which defines a validity region in $\mathbb{R}^{|\mathcal{F}|}$. We first derive an analytical validity region based on the OPF basis, which by construction guarantees that the LMCE remains the same, before introducing an iterative procedure that recovers a larger region by checking directly for changes in the LMCE. % invariance directly.

\subsubsection{Analytical Validity Regions: }
\label{sec:analytical_validity}

For each flexible node $n \in \mathcal{F}$, define $r_n \in \mathbb{R}^m$ 
as the unit perturbation vector with a single nonzero entry of 1 at the row corresponding to node $n$'s power balance constraint and zero elsewhere. 
%Intuitively, $r_n$ encodes which equation in the active constraint system is affected by a demand change at node $n$. 
Collect these vectors as columns of the matrix $R = [r_{n_1}, \dots, r_{n_{|\mathcal{F}|}}] \in \mathbb{R}^{m \times |\mathcal{F}|}$, and let $\Delta D \in \mathbb{R}^{|\mathcal{F}|}$ denote the vector of simultaneous load shifts, where entry $\Delta D_n$ is the change in demand at node $n \in \mathcal{F}$. Since the basic variables respond linearly to right-hand side perturbations, the combined response to simultaneous load shifts across all flexible nodes is

\begin{equation}
    \Delta x_B = (B^\star)^{-1} R\, \Delta D,
\end{equation}
where $R\,\Delta D \in \mathbb{R}^m$ is the total perturbation to the 
right-hand side of the active constraints. Within the fixed basis, each basic variable $x_i$ then evolves as

% Recall from Section~\ref{sec:lmce} that a load change at a single node $n$ perturbs the right-hand side of the active constraints via the vector 
% Recall from Section~\ref{sec:lmce} that a load change at a single node $n$ perturbs the right-hand side of the active constraints via the vector $r_n \in \mathbb{R}^m$, which has a single nonzero entry of 1 at the row 
% corresponding to node $n$'s power balance equation and zero elsewhere. When load shifts occur simultaneously across all flexible nodes, each node perturbs its own power balance equation independently by $\Delta D_n$, so the total perturbation to the right-hand side of the active constraints is

% \begin{equation}
%     \sum_{n \in \mathcal{F}} r_n \Delta D_n.
% \end{equation}

% Since the basic variables respond linearly to perturbations in the right-hand side of the active constraints, as established in Section~\ref{sec:lmce}, the combined response to simultaneous load shifts across all flexible nodes is

% \begin{equation}
%     \Delta x_B = (B^\star)^{-1} \sum_{n \in \mathcal{F}} r_n \Delta D_n,
% \end{equation}

% which we write compactly as
% \begin{equation}
%     \Delta x_B = (B^\star)^{-1} R\, \Delta D,
% \end{equation}

%where $R = [r_{n_1}, \dots, r_{n_{|\mathcal{F}|}}] \in \mathbb{R}^{m \times |\mathcal{F}|}$ collects the single-node perturbation vectors for each flexible node. 
\begin{equation}
    x_i = x_i^\ast + \left[(B^\star)^{-1} R\right]_i \Delta D,
\end{equation}
where $x_i^\ast$ is the optimal value of $x_i$ at the base operating point and $[(B^\star)^{-1} R]_i$ is the $i$-th row of $(B^\star)^{-1} R$. To maintain the current OPF basis and ensure the LMCE remains unchanged, $x_i$ must remain within its lower and upper bounds $[\ell_i, u_i]$, determined by generation capacity limits, transmission limits, and positivity of slack variables. Substituting the linear response into $\ell_i \leq x_i \leq u_i$ and rearranging gives one upper and one lower half-space constraint on $\Delta D$ per basic variable:
\vspace{-0.2em}
\begin{align}
    \left[(B^\star)^{-1} R\right]_i \Delta D &\leq u_i - x_i^\ast, \label{eq:upper_hp}\\
    -\left[(B^\star)^{-1} R\right]_i \Delta D &\leq x_i^\ast - \ell_i. \label{eq:lower_hp}
    \vspace{-0.5em}
\end{align}

% The analytical validity region $\mathcal{V}^{\mathrm{A}}$ is the intersection of all such half-planes over all basic variables, collectively ensuring that no basic variable exceeds its bounds for any simultaneous load shift $\Delta D$:
The analytical validity region $\mathcal{V}^{\mathrm{A}}$ is the intersection of all half-space constraints of the form \eqref{eq:upper_hp} and \eqref{eq:lower_hp} over all basic variables $i$, taking the tightest bound in each direction to collectively ensure that no basic variable exceeds its bounds for any simultaneous load shift $\Delta D$:
\vspace{-0.2em}
\begin{equation}
    \mathcal{V}^{\mathrm{A}} =
    \left\{\Delta D :
    \begin{aligned}
    &(B^\star)^{-1} R\, \Delta D \leq u - x_B^\ast, \\
    &-(B^\star)^{-1} R\, \Delta D \leq x_B^\ast - \ell
    \end{aligned}
    \right\},
    \label{eq:analytical_region}
    \vspace{-0.2em}
\end{equation}

%where $u = (u_i)_i$ and $\ell = (\ell_i)_i$ collect the upper and lower bounds over all basic variables. 
where $u, \ell \in \mathbb{R}^m$ are the vectors of upper and lower bounds on the basic variables. This defines a convex polytope in $\mathbb{R}^{|\mathcal{F}|}$. %Because basis invariance guarantees LMCE invariance, $\mathcal{V}^{\mathrm{A}}$ is a conservative (inner) bound on the true region of LMCE invariance.
By construction, $\mathcal{V}^{\mathrm{A}}$ is a conservative inner approximation of the true LMCE-invariant region.

% Note that the scalar validity range for single bus perturbations defined in \cite{nilges2025} can be recovered by restricting the load shifts as $\Delta D = \lambda v$. Here, $v \in \mathbb{R}^{|\mathcal{F}|}$ is a direction vector defining the relative participation of each flexible node, normalized such that $\sum_{n \in \mathcal{F}} |v_n| = 1$, and $\lambda \in \mathbb{R}$ is a scalar representing the total magnitude of the load shift. 
Note that the scalar validity range for single bus perturbations defined in \cite{nilges2025} can be recovered by restricting the load shifts as $\Delta D = \mu v$. Here, $v \in \mathbb{R}^{|\mathcal{F}|}$ is a direction vector defining the relative participation of each flexible node, normalized such that $\sum_{n \in \mathcal{F}} |v_n| = 1$, and $\mu \in \mathbb{R}$ is a scalar representing the total magnitude of the load shift.
This demonstrates that the scalar validity ranges from prior work are a special case of the more flexible validity regions derived here. 

% To recover the scalar validity range along a fixed direction, we parameterize the joint load shift as $\Delta D = \lambda v$, where $v \in \mathbb{R}^{|\mathcal{F}|}$ is a direction vector defining the relative participation of each flexible node, normalized such that $\sum_{n \in \mathcal{F}} |v_n| = 1$, and $\lambda \in \mathbb{R}$ is a scalar representing the total magnitude of the load shift. Substituting into~\eqref{eq:analytical_region}, each basic variable then evolves linearly as $x_i(\lambda) = x_i^\ast + \Delta x_{B,i}\,\lambda$, where $\Delta x_{B,i}$ is the $i$-th entry of $(B^\star)^{-1}Rv$. The largest step $\lambda$ can take before any variable hits its bound is determined by the most restrictive variable, giving the allowable step
% \begin{equation}
% \Delta_i =
% \begin{cases}
% \displaystyle\frac{u_i - x_i^\ast}{\Delta x_{B,i}}, & \Delta x_{B,i} > 0,\\[6pt]
% \displaystyle\frac{\ell_i - x_i^\ast}{\Delta x_{B,i}}, & \Delta x_{B,i} < 0,
% \end{cases}
% \label{eq:delta_multi}
% \end{equation}

% The LMCE therefore remains valid for all load shifts satisfying
% \begin{equation}
%     \lambda \in [\lambda_{\min},\,\lambda_{\max}], 
% \end{equation}

% where 

% \begin{equation}
% \lambda_{\max} = \min_{i:\,\Delta_i > 0} \Delta_i,
% \qquad
% \lambda_{\min} = \max_{i:\,\Delta_i < 0} \Delta_i.
% \end{equation}

\begin{figure}[t]
    \centering
	\includegraphics[trim={0cm 0cm 0cm 0cm}, clip,width=1.0\linewidth]{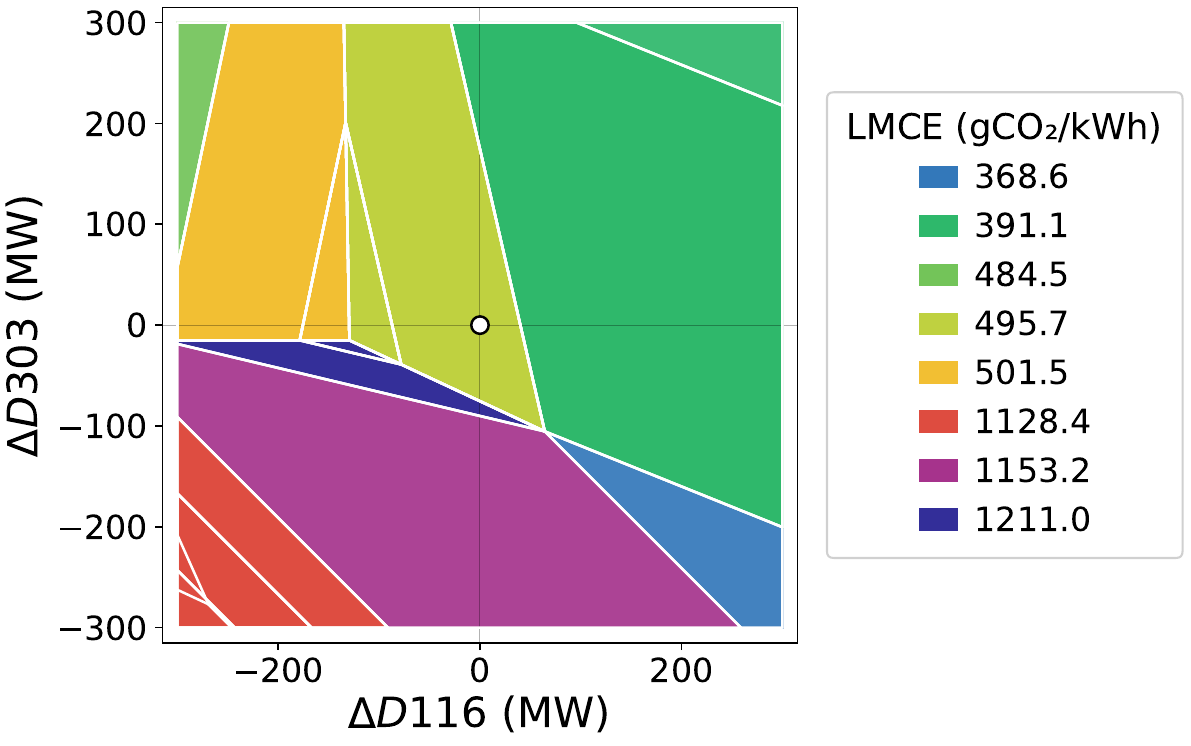}
	\caption{\small Partition of the two-bus load-shift space spanned by buses 116 and 303 of the RTS-GMLC system at hour 20 of 2020/01/02. White lines separate distinct OPF bases, and colors indicate the LMCE value. The white dot marks the baseline operating point.}
	\label{fig:onebusvisual}    
     \vspace{-1.0em}
\end{figure}

% \begin{figure}[t]
%     \centering
% 	\includegraphics[trim={0cm 0cm 0cm 0cm}, clip,width=0.85\linewidth]{lmce_tiling_303_h20.pdf}
% 	\caption{\small LMCE and validity range for node~12 of the IEEE-24 RTS system across load perturbations. The blue band marks the analytical range, the purple band marks the area expanded by the iterative range. The light grey lines show analogous LMCE responses for other buses under perturbations at their respective buses.}
% 	\label{fig:onebusvisual}    
%      \vspace{-1em}

% \end{figure}

\subsubsection{Iterative Validity Region}
\label{sec:iterative_validity}

The analytical validity region $\mathcal{V}^{\mathrm{A}}$ guarantees that the LMCE remains unchanged by ensuring the OPF basis does not change, but an unchanged basis is only a sufficient condition for an unchanged LMCE, not a necessary one. In particular, when successive marginal generators share identical emissions rates, a situation commonly encountered during periods of high renewable generation, the LMCE remains unchanged even though the OPF basis changes. As a result, $\mathcal{V}^{\mathrm{A}}$ may be smaller than the true set of load shifts for which the LMCE remains unchanged.

To recover a larger region over which the LMCE remains unchanged, we explore neighboring OPF basis regions adjacent to $\mathcal{V}^{\mathrm{A}}$ and check whether the LMCE remains unchanged there. As illustrated in Figure~\ref{fig:onebusvisual}, the load shift space partitions into basis regions, where same-colored neighbors have identical LMCE despite different active constraints. These non-consequential basis changes are exactly what the iterative method extends across. Each neighboring basis region is itself a convex polytope $\mathcal{P}_k$ in $\mathbb{R}^{|\mathcal{F}|}$, and is accessible by crossing one of the facets of the current polytope. For each facet of $\mathcal{V}^{\mathrm{A}}$, we evaluate the LMCE at a test point slightly beyond the facet,
\begin{equation}
    \Delta D_{\mathrm{test}} = \Delta D_{\mathrm{facet}} + \varepsilon \hat{n},
\end{equation}
where $\Delta D_{\mathrm{facet}}$ is a point on the facet, $\hat{n}$ is the outward normal to the facet, and $\varepsilon > 0$ is a user-specified step size. %While we probe a single point per facet for computational efficiency, probing multiple points along a facet would reduce the risk of missing a valid neighboring region at the cost of additional OPF solves. 
If the LMCE at the test point differs from its baseline value by more than a user-specified tolerance $\tau_{\mathrm{LMCE}} > 0$, i.e. if
\begin{equation}
\lvert\mathrm{LMCE}_n(\Delta D_{\mathrm{test}}) - \mathrm{LMCE}_n(0)\rvert > \tau_{\mathrm{LMCE}},
\end{equation}
the facet is identified as a true validity boundary. Otherwise, the OPF is re-solved at the test point, the new basis polytope $\mathcal{P}_k$ is computed, and it is added to a queue of accepted polytopes to be explored. This breadth-first search continues until all facets of all accepted polytopes have been checked and no new LMCE-preserving neighbors remain. The iterative validity region is then defined as the union of all accepted polytopes,
% \begin{equation}
%     \mathcal{V}^{\mathrm{I}} = \bigcup_{k \in \mathcal{K}_{\mathrm{LMCE}}} \mathcal{P}_k,
% \end{equation}
\begin{equation}
    \mathcal{V}^{\mathrm{I}} = \textstyle\bigcup_{k \in \mathcal{K}_{\mathrm{LMCE}}} \mathcal{P}_k,
\end{equation}
where \(\mathcal{K}_{\mathrm{LMCE}}\) is the set of indices of all accepted basis regions for which the LMCE values at the flexible buses remain within
the tolerance \(\tau_{\mathrm{LMCE}}\) of their baseline values. By construction, $\mathcal{V}^{\mathrm{A}} \subseteq \mathcal{V}^{\mathrm{I}}$.  We assume non-degenerate OPF solutions such that each iteration crosses into a neighboring basis region. In practice, small perturbations to identical generator costs can remove degeneracy.

\subsubsection{Convex Outer Approximation}
\label{sec:convex_validity}

Since $\mathcal{V}^{\mathrm{I}}$ is a union of polytopes, it is not necessarily convex. This makes it difficult to include, e.g., as a constraint in a load-shifting optimization problem (as further described in Section~\ref{sec:optimization}). We therefore outer approximate $\mathcal{V}^{\mathrm{I}}$ by its convex hull $\mathrm{conv}(\mathcal{V}^{\mathrm{I}})$. To compute this, we first enumerate the vertices of each accepted polytope $\mathcal{P}_k$ from its half-space representation, then compute the convex hull of the combined vertex set. The resulting convex hull is converted back to half-space form
    \vspace{-1em}

\begin{equation}
    \mathrm{conv}(\mathcal{V}^{\mathrm{I}}) = \{\Delta D \in \mathbb{R}^{|\mathcal{F}|} : A\,\Delta D \leq b\},
\end{equation}

% and enforced directly as a constraint in the optimization. The convex hull is an outer approximation of $\mathcal{V}^{\mathrm{I}}$, since it may include points that lie between accepted polytopes but outside any individual polytope. However, as we show in Section~\ref{sec:results}, this approximation only introduces a small prediction error in practice, which remains negligible compared to the additional emissions reductions enabled by the larger feasible region.

and enforced directly as an optimization constraint. The convex hull is an outer approximation of $\mathcal{V}^{\mathrm{I}}$, since it may include points that lie in the convex hull of accepted polytopes but outside any individual accepted polytope. However, as shown in Section~\ref{sec:results}, this approximation introduces only a small prediction error in practice, which remains negligible compared to the additional emissions reductions from larger feasible regions.

We note that for a fixed load shifting direction $v$, this procedure reduces to the scalar iterative validity range, where the breadth-first search over facets simplifies to checking whether the LMCE remains unchanged at the two scalar boundaries $\mu_{\min}$ and $\mu_{\max}$ and extending the range one basis region at a time. In this case, no convex hull approximation is needed, and the iterative validity range is exact. This convex form is required for direct inclusion in the load-shifting optimization described in Section~\ref{sec:optimization}.

\section{Validity-Constrained Load Shifting Optimization}
\label{sec:optimization}

%\subsection{Problem Formulation}

The computation of LMCEs and their respective validity region developed in Section~\ref{sec:LMCE_validity_range_comp}
provides, for each operating period, a metric that maps a change in load to a change in emissions, together with the region over which that mapping remains valid. We now demonstrate how knowledge of the LMCE and validity regions can be used to inform a %incorporate these quantities into a coordinated 
spatio-temporal load-shifting optimization.

\begin{figure*}[t]
    \centering
	\includegraphics[trim={0cm 0cm 0cm 0cm}, clip,width=0.98\linewidth]{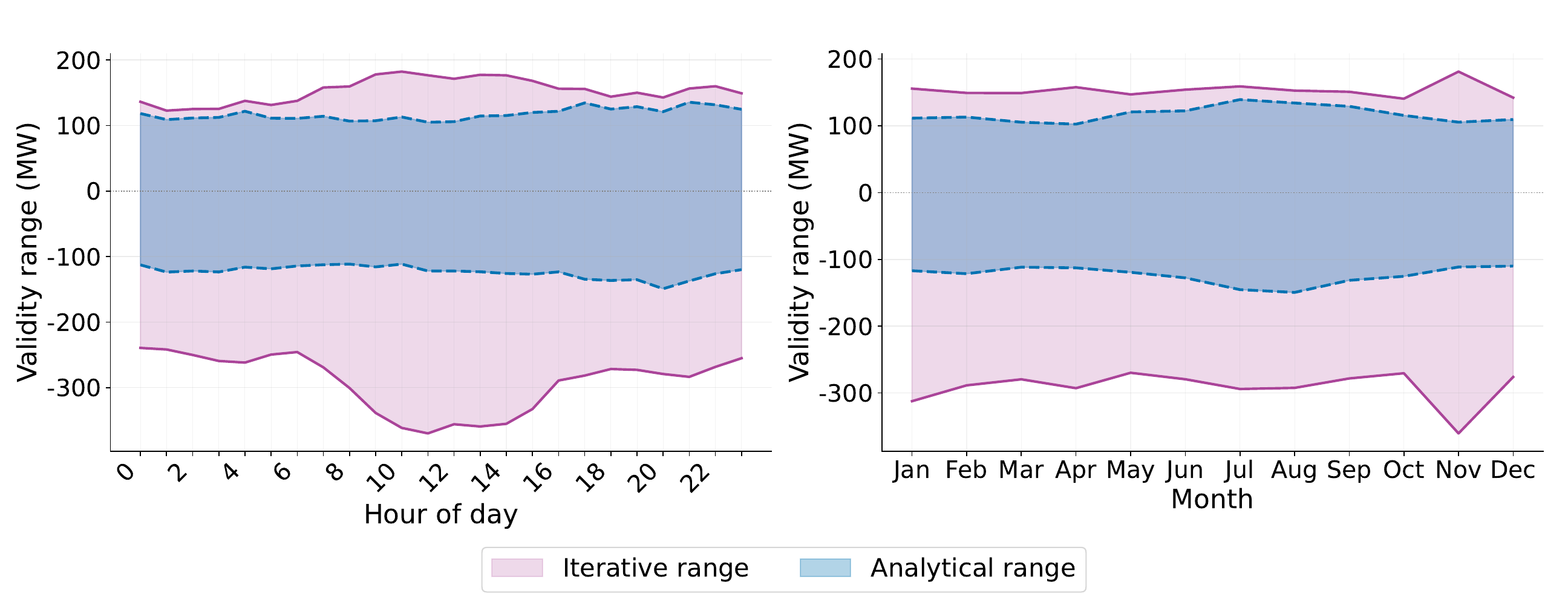}
	\caption{\small Mean analytical and iterative LMCE validity ranges over all buses and hours of the 2020 RTS-GMLC dataset, aggregated by hour of day (left) and month (right).}
	\label{fig:annual}  
        \vspace{-0.85em}
\end{figure*}

\subsection{Optimization Problem Formulation}
For this optimization problem,
let $\mathcal{F}$ denote the set of flexible nodes and $\mathcal{T}$ the scheduling horizon. The decision variable ($\Delta D_{n,t}$) represents the change in demand at flexible node $n\in\mathcal{F}$ during period $t\in\mathcal{T}$, where positive values correspond to increased demand and negative values correspond to demand reduction.
Further, let $\lambda^{\mathrm{LMCE}}_{n,t}$ denote the baseline LMCE at $n$ during $t$, obtained by solving the original DC-OPF~\eqref{eq:dcopf} at the unshifted load profile.
We formulate the spatio-temporal load-shifting problem as follows:
\begin{align}
\min_{\Delta D} \quad
&
\sum_{t\in\mathcal{T}}
\sum_{n\in\mathcal{F}}
\lambda^{\mathrm{LMCE}}_{n,t}
\Delta D_{n,t}&&
\label{eq:full_obj}
\\
\mathrm{s.t.}\quad
&
\sum_{t\in\mathcal{T}}
\sum_{n\in\mathcal{F}}
\Delta D_{n,t}
=0
\label{eq:full_balance}
\\
&
\bar{D}_n^{\min}
\le
\Delta D_{n,t}
\le
\bar{D}_n^{\max}, &&\forall n\!\in\!\mathcal{F},\; t\!\in\!\mathcal{T}
\label{eq:full_flex}
\\
&
-D_{n,t}^0
\le
\Delta D_{n,t}, &&\forall n\!\in\!\mathcal{F},\; t\!\in\!\mathcal{T}
\label{eq:full_baseline}
\\
%&\hspace{3.5cm} 
%\forall n\in\mathcal{F},\; t\in\mathcal{T}. \notag
%\\
&
\Delta D_t \in \mathcal{V}_t,
    \qquad &&\forall\, t \in \mathcal{T},
%A_t \Delta D_t
%\le
%b_t,
%\qquad
%\forall t\in\mathcal{T}.
\label{eq:full_validity}
\end{align}
Here, the objective \eqref{eq:full_obj} minimizes the total anticipated change in system emissions, expressed as the sum over changes in load $\Delta D_{n,t}$ multiplied by the corresponding LMCE values $\lambda^{\mathrm{LMCE}}_{n,t}$ across all nodes and time steps. Since beneficial shifts make this sum negative, we report the emissions reduction as its negation. %Constraint \eqref{eq:full_balance} requires that the sum of all load shifts across nodes and time steps equals zero, redistributing load across buses and time rather than creating or eliminating it, as is realistic for loads such as data centers.
Constraint~\eqref{eq:full_balance} requires that the sum of all load shifts across nodes and time steps equals zero, redistributing load across buses and time rather than creating or eliminating it. This reflects loads such as geographically distributed data centers, which can migrate workloads across locations in addition to shifting them in time \cite{lindberg2022}.
Constraint \eqref{eq:full_flex} enforces that the load shifting actions adhere to the load shifting capacity defined by the lower and upper bounds $\bar{D}_n^{\min}, \bar{D}_n^{\max}$, while \eqref{eq:full_baseline} avoids negative load, and is redundant if $\bar{D}_n^{\min}$ in \eqref{eq:full_flex} is chosen such that $-\bar{D}_n^{\min} \leq D_{n,t}^0$ for all $t$. Finally, \eqref{eq:full_validity} represents the set of constraints that limit load shifts to remain within the validity region $\mathcal{V}_t$. Depending on the policy considered, \(V_t\) is given by the analytical validity region \(V_t^{A}\), the convex outer approximation of the iterative validity region \(\operatorname{conv}(V_t^{I})\), or the unconstrained set \(\mathbb{R}^{|F|}\). 

\subsection{Problem Variants}
We consider three problem variants with different definitions of the validity region constraints.
%\begin{itemize}
 %   \item \textbf{Iterative:} 
    \paragraph{Iterative:} In our proposed method, load shifts are constrained to remain within the convex outer approximation of the iterative validity region  $\mathcal{V}^{\mathrm{I}}$, expressed as a set of linear constraints
    \begin{equation}
        A_t^I\Delta D_t\le b_t^I.
        \label{eq:iterative}
    \end{equation}
    %\item \textbf{Analytical:} 
\paragraph{Analytical:} In this benchmark, load shifts remain within the more conservative analytical validity region $\mathcal{V}^{\mathrm{A}}$, expressed as a set
    \begin{equation}
        A_t^A\Delta D_t\le b_t^A.
        \label{eq:iterative}
    \end{equation}
    %\item \textbf{Unconstrained:} 
    \paragraph{Unconstrained:} In this benchmarking method, we consider load shifting that is agnostic to the validity range of the LMCE. In this case, 
    the validity region is defined as $\mathcal{V}_t = \mathbb{R}^{|\mathcal{F}|}$, 
    meaning that load shifts are constrained only by the load shifting capacity expressed through \eqref{eq:full_flex}, \eqref{eq:full_baseline}. 

\section{Results}
\label{sec:results}

To demonstrate the benefit of our proposed validity region computation, we conduct two sets of experiments using a full year of data for the RTS-GMLC system. First, we compare the analytical and iterative validity ranges. Second, we evaluate the benefit of integrating the extended validity regions in the carbon-aware spatio-temporal load shifting optimization. 

\subsection{Experimental Setup}
The proposed framework is evaluated using the RTS-GMLC test system \cite{8753693}, which contains 73 buses, multiple conventional and renewable generators, and a full year of 2020 operating data. Using hourly generation, load, wind, and solar profiles, we generate a sequence of independent DC-OPF operating points. For each hour, we solve a baseline DC-OPF to obtain the optimal dispatch and associated LMCE values, and apply the analytical and iterative procedures of Sections~\ref{sec:analytical_validity}--\ref{sec:iterative_validity} to compute the validity regions.

In all our experiments, the iterative procedure uses a step size of $\varepsilon = 1$~MW and an LMCE change tolerance of 
$\tau_{\mathrm{LMCE}} = 0.01$~kg\,CO$_2$/MWh when checking whether the LMCE can be extended. These values are chosen to detect true changes in the marginal emissions signal while rejecting numerical noise. In our optimization experiments, each flexible bus is assigned a minimum and maximum load adjustment capacity of $\bar{D}_n^{\min} = -300$~MW, $\bar{D}_n^{\max}=300$~MW, reflecting the aggregate flexibility of large industrial or data center loads. 

%The optimization is solved over a 24-hour horizon, and two policies are compared: an analytical policy enforcing the basis-preserving validity region and the proposed iterative policy using the larger LMCE-invariant region. After optimization, the modified load profile is applied to the RTS-GMLC system and the DC-OPF is re-solved for every hour, enabling direct ex post comparison of predicted and realized emissions.

All experiments were run on a MacBook Pro (Apple M3 Max, 64 GB RAM) using Julia~v1.11.5~\cite{bezanson2017julia}, JuMP~v1.27.0~\cite{lubin2023jump}, and HiGHS.jl~v1.19.0~\cite{huangfu2018parallelizing} (HiGHS solver~v1.14.0). Code is available upon request.

% Critically, the load swap direction is precisely the operationally relevant direction for coordinated carbon-aware shifting — it redistributes consumption toward lower-LMCE buses without changing total system demand. The analytical method renders this direction nearly infeasible for coordinated optimization, while the iterative method recovers a reliable coordination space of several hundred MW. This motivates both the iterative extension and the validity-constrained optimization framework developed in Section 3.

\subsection{Iterative vs. Analytical Validity Regions}
\paragraph{Single-bus validity ranges} We first compare the single-bus validity ranges obtained with the iterative and analytical methods across all buses and operating hours, and characterize seasonal and diurnal variation in the size of the validity regions. The single-bus case provides an interpretable baseline for evaluating the iterative method before extending to joint load shifts.
%As stated previously, the analytical method is built upon basis invariance, which is only a sufficient condition for LMCE invariance. When successive basis regions produce identical LMCE vectors, the analytical method terminates the validity range prematurely, despite there being no change in the carbon signal.
%The analytical validity method developed in Section~\ref{sec:analytical_validity} identifies the range of load perturbations for which the underlying OPF basis remains unchanged. However, basis invariance is only a sufficient condition for LMCE invariance. When successive basis regions produce identical LMCE vectors, the analytical method terminates the validity range prematurely despite there being no change in the underlying carbon signal.
% To quantify this effect across the full system, we compare analytical and iterative single-bus validity ranges over all $73$ buses and $8,784$ operating hours. For our test case, the iterative procedure extends the upper validity bound in $19.1\%$ of bus-hours and the lower bound in $99.2\%$ of bus-hours. The extension rate is robust across network positions, ranging from $13.8\%$ to $22.2\%$ across buses with a median of $19.3\%$.  with median improvements of 152 MW and 117 MW over the corresponding analytical ranges respectively during hours when the hybrid did improve on analytical. 
As part of this experiment, we compute analytical and iterative single-bus validity ranges over all $73$ buses and $8{,}784$ operating hours.%, summarized in Figure~\ref{fig:annual}. The two bounds behave asymmetrically. 

We observe that the validity ranges behave differently in the positive (load increasing) and negative (load decreasing) directions. 
For the positive direction, the iterative procedure extends the range in $13.8\%$ to $22.2\%$ of operating hours depending on the bus,
with a median extension of $19.3\%$ or $152$~MW when an extension occurred. 
The negative direction exhibits a qualitatively 
different pattern: the iterative procedure extended it in $99.2\%$ of operating hours, with a median extension of $117$~MW. 
%The results indicate that in the negative direction, generator limits are frequently reached without changing the emissions rate of the marginal generator, causing the analytical method to systematically underestimate downward flexibility. Although the validity range is extended less frequently in the positive direction, the extensions tend to be larger in magnitude when they occur.
This asymmetry reflects the fact that in the downward direction, generator limits are frequently reached without changing the marginal emissions rate, causing the analytical method to systematically underestimate downward flexibility, although when extensions do occur in the positive direction, they tend to be larger in magnitude.

To discuss these results in more detail, Figure~\ref{fig:annual} shows the average validity ranges for the analytical and iterative methods, broken down by hour of day (left) and month (right). In the negative direction, we observe that the iterative validity range extends on average $250$--$400$~MW below the analytical validity range depending on hour and season, while the two methods remain more closely aligned in the positive direction.
% We further observe that the iterative method extends the validity range most effectively when renewable generation is high. 
% %Extension rates peak at $59.5\%$ 
% During the middle of the day, when solar generation is high, the iterative method extends the validity range on average by $32.7\%$, compared to
% $10.6\%$ overnight. Seasonally, the month of November, which coincides with peak wind, has the highest average extensions of $31.1\%$. %, coinciding with peak wind) and August the lowest ($11.2\%$). 
% When comparing hours with different LMCE regimes, we observe that during hours with near-zero LMCE, the range is extended by an average of $59.5\%$, compared to $15.1\%$ during fossil-marginal hours.
The iterative method is most beneficial during periods of high renewable generation. Extensions are larger during midday solar hours, averaging a 32.7\% increase in validity range compared to 10.6\% overnight, and most pronounced during near-zero LMCE conditions, where the validity range increases by an average of 59.5\% compared to 15.1\% during fossil-marginal hours. Seasonal trends are consistent with this pattern, with the largest extensions occurring in November, coinciding with high wind generation.
% This pattern has a clear physical explanation. When renewable output is high, the marginal generator often has limited capacity (as average renewable generators have lower capacity than conventional generators) and consecutive OPF bases often involve generators with identical or nearly identical  emissions rates. Changes in the OPF basis therefore occur already at smaller load shifts and more frequently without changing the underlying  LMCE, causing the analytical method to terminate the validity range prematurely. %  at what are in fact spurious bound hits. 
% The iterative method detects this and continues, recovering the true LMCE boundary.

This pattern reflects the underlying dispatch dynamics. During high-renewable periods, basis pivots frequently correspond to transitions among infra-marginal, marginal, and super-marginal generators with identical or nearly identical emissions rates. In addition, renewable generation is often distributed across many smaller units rather than a few large conventional generators, causing the marginal set to change more frequently as individual units reach their limits. Although these transitions alter the OPF basis and trigger the analytical validity boundary, they do not meaningfully change the LMCE itself. The iterative method identifies these non-consequential basis changes and continues until a genuine change in the marginal emissions signal is observed, recovering a larger region.

Since the iterative range is guaranteed to contain the analytical range, any additional flexibility it recovers represents valid operating space that the 
analytical method conservatively excludes. As shown in  Figure~\ref{fig:annual}, these extensions appear systematically throughout the year rather than at isolated operating points, with the largest  deviations during high-renewable periods. Given that hours with low carbon energy are often the ones that are most valuable for load shifting, it is clear that the iterative method provides valuable additional information compared with the analytical method.

\begin{figure}[t]
    \centering
	\includegraphics[trim={0cm 0cm 0cm 0cm}, clip,width=0.87\linewidth]{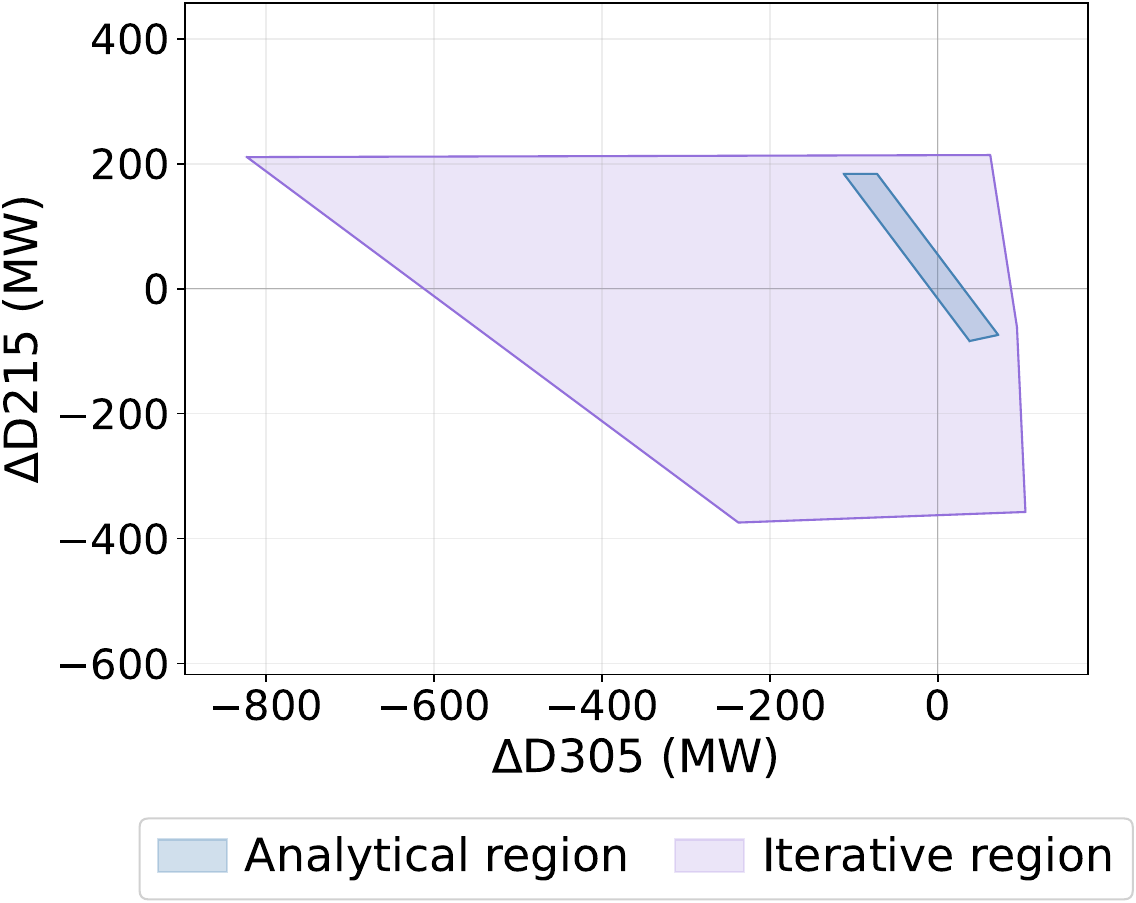}
	\caption{\small
% Analytical (blue) and iterative (purple) LMCE validity regions in the two-bus load-shift space spanned by buses 215 and 305 at hour 10 of 2020/11/07 for the RTS-GMLC system. 
Analytical (blue) and iterative (purple) LMCE validity regions in the two-bus load-shift space spanned by buses 215 and 305 at hour 10 of 2020/11/07 ($\text{LMCE} = 0.0\text{ gCO}_2/\text{kWh}$ at both buses).
}
	\label{fig:polar}    
\vspace{-1.0em}

\end{figure}

\begin{table*}[t]
\centering
\caption{\small Annual load-shifting performance under unconstrained, analytical, and
iterative validity constraints across three bus pairs.}
\label{tab:annual_results}
\renewcommand{\arraystretch}{1.06}
\setlength{\tabcolsep}{5.0pt}
\small
\begin{tabular}{llcccccc}
\toprule
\textbf{Bus Pair}
& \textbf{Policy}
& \shortstack{\textbf{Predicted}\\\textbf{(kt)}}
& \shortstack{\textbf{Realized}\\\textbf{(kt)}}
& \shortstack{\textbf{Median Daily}\\\textbf{Reduction (t/day)}}
& \shortstack{\textbf{Pred. Error}\\\textbf{(\% of predicted)}}
& \shortstack{\textbf{Days Iterative}\\\textbf{$>$ Analytical}}
\\
\midrule
\multirow{4}{*}{101 \& 201}
& Unconstrained        & 1,438.1 & 443.3 & 1,005 & 69.2\% & ---          \\
\cmidrule(l){2-7}
& Analytical           & 226.3   & 226.3 & 861   & 0\%     & ---   \\
& Iterative            & 258.2   & 258.2 & 1,087 & 0.003\% & 353 (96.5\%) \\
& \textit{Improvement} & \textit{--} & \textit{+14.1\%} & \textit{+226} & \textit{--} & \textit{+353} \\
\midrule
\multirow{4}{*}{205 \& 301}
& Unconstrained        & 1,571.4 & 831.3 & 2,193 & 47.1\% & ---          \\
\cmidrule(l){2-7}
& Analytical           & 231.0   & 231.0 & 825   & 0\%     & ---   \\
& Iterative            & 257.0   & 257.0 & 948   & 0.008\% & 343 (93.7\%) \\
& \textit{Improvement} & \textit{--} & \textit{+11.2\%} & \textit{+123} & \textit{--} & \textit{+343} \\
\midrule
\multirow{4}{*}{116 \& 303}
& Unconstrained        & 1,780.9 & 650.9 & 1,177 & 63.5\% & ---          \\
\cmidrule(l){2-7}
& Analytical           & 290.1   & 290.1 & 793   & 0\%     & ---   \\
& Iterative            & 325.5   & 325.5 & 889   & 0.015\% & 347 (94.8\%) \\
& \textit{Improvement} & \textit{--} & \textit{+12.2\%} & \textit{+96}  & \textit{--} & \textit{+347} \\
\bottomrule
\end{tabular}
    \vspace{-0.8em}

\end{table*}

\begin{figure*}[t]
    \centering
    \includegraphics[trim={0cm 0cm 0cm 0cm}, clip, width=0.95\linewidth]{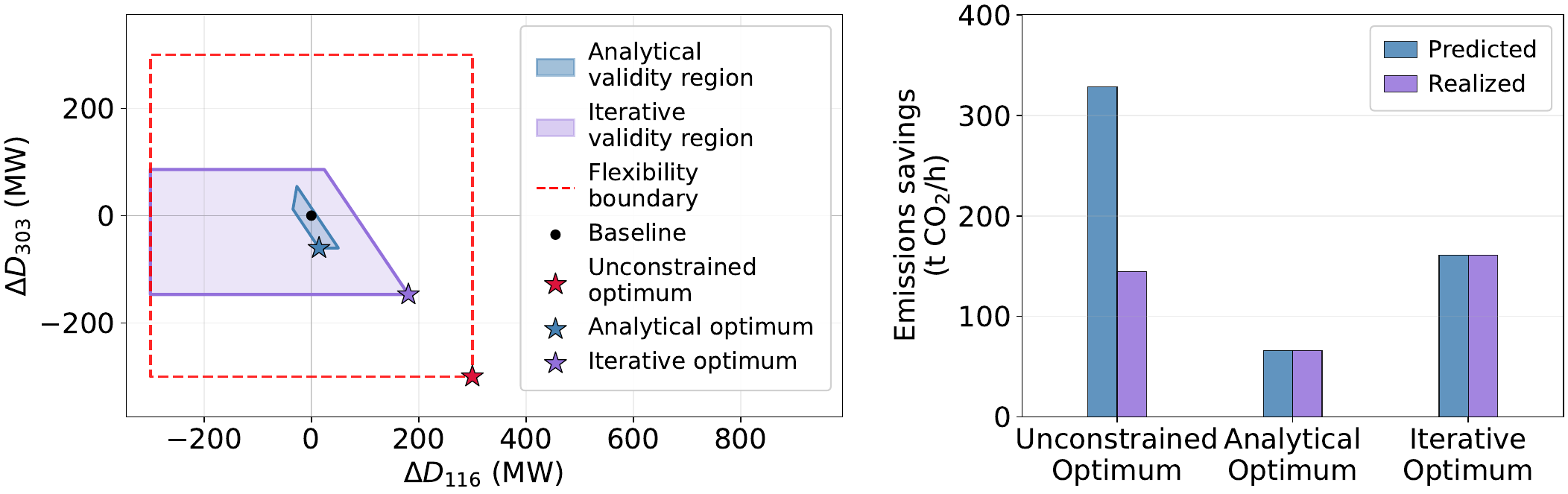}
    \caption{\small LMCE validity regions and policy comparison for buses 116 and 303, at hour 11 of 2020/03/03.
    \textit{Left:} Two-bus load-shift space showing analytical and iterative validity regions
    with optimal shifts for each policy. \textit{Right:} Predicted vs.\ realized emissions
    savings, confirming that validity-constrained policies eliminate prediction error.}
    \label{fig:case-study}
    \vspace{-0.7em}

\end{figure*}

\paragraph{Multi-bus validity regions}
To understand the benefit of the iterative method in a load shifting application involving multiple buses, we next compute the validity region for a pair of buses. Figure~\ref{fig:polar} shows the analytical and iterative validity regions for buses 215 and 305 at an hour representative of near-zero LMCE conditions driven by high renewable generation. 
The analytical validity region (blue) is substantially smaller than the iterative validity region (purple). However, the difference between the two methods depends on the direction of the load shift. In directions where we are swapping load between the two nodes (upper left and lower right quadrant) the analytical method has a wider range, compared to directions where we are either adding or subtracting load at both nodes (upper right and lower left quadrant). 
%explicit gains depend on whether the confined to a narrow band along the single-bus axes with little admissible range in coordinated directions. The iterative region (purple) is substantially larger, with the largest extensions exceeding $400$~MW occurring in the net load-change directions (simultaneous increase or decrease at both buses). Load-swap directions show only modest iterative gains.

% This pattern is physically interpretable. Simultaneous net load changes allow the system to traverse many OPF basis transitions while the marginal generator and its emissions rate remain unchanged, since the dispatch adjusts gradually across a sequence of generators with similar characteristics. The analytical method terminates at the first such transition, severely underestimating the admissible range. Load swaps redistribute consumption spatially and more quickly 
% encounter generators with differing emissions, producing genuine LMCE changes at smaller magnitudes. The iterative method correctly distinguishes basis transitions from true LMCE changes in all directions, recovering a feasible region that is both larger and qualitatively different in shape from the analytical approximation. The operational consequences of this extended feasible region are evaluated in the following section.

This difference occurs because net load changes, where total consumption increases or decreases, are more likely to be limited by generator limits than transmission constraints. When a generator bound is hit, the next marginal generator often has a similar emissions rate, and the iterative method can frequently recover a larger validity range. Load swaps, where consumption shifts spatially with no net change in total demand, are more often limited by transmission constraints. Congestion often involves multiple marginal generators and is therefore more likely to change the marginal emissions rate. As a result, the iterative method leads to a smaller extension in the LMCE validity range compared to the analytical method.

\subsection{Case Study: Validity-Constrained Load Shifting}

% \begin{table*}[t]
% \centering
% \caption{Annual performance of LMCE-guided load shifting under analytical and iterative validity constraints.}
% \label{tab:annual_results}

% \begin{tabular}{lcccc}
% \toprule
% \textbf{Policy}
% &
% \shortstack{\textbf{Annual CO$_2$}\\
% \textbf{Reduction (Mkg)}}
% &
% \shortstack{\textbf{Mean Daily CO$_2$}\\
% \textbf{Reduction (kg/day)}}
% &
% \shortstack{\textbf{Prediction}\\
% \textbf{Error (kg/h)}}
% &
% \shortstack{\textbf{Days}\\
% \textbf{Best}}
% \\

% \midrule

% Analytical & 290.1 & 792,623 & 0 & 19 (5.2\%) \\
% Iterative     & 325.5 & 889,264 & 0 & 347 (94.8\%) \\

% \midrule

% Iterative Improvement & +12.2\% & +96,641 & -- & +328 days \\

% \bottomrule
% \end{tabular}

% \end{table*}

We now evaluate the operational impact of iterative validity regions through a year-long spatio-temporal load-shifting study on the RTS-GMLC system.
% The three bus pairs considered here each involve simultaneous two-bus load shifts, directly exercising the multi-bus validity regions derived in Section 2.2.1, and the results in Table 1 therefore serve as their operational validation.
%The three bus pairs each involve simultaneous two-bus load shifts, directly exercising the multi-bus validity regions of Section~\ref{sec:analytical_validity}. The results in Table~\ref{tab:annual_results} thus serve as their operational validation.
% Although the optimization formulation allows us to consider any number of nodes with flexible loads, our study focuses on load shifting between two buses to allow for easy visualization of results and maintaining computational tractability. 
Although the proposed framework applies to arbitrary sets of flexible buses, we focus on two-bus load shifting. %, which is the smallest setting in which coordinated validity regions differ meaningfully from the single-bus validity ranges of prior work.
We consider three pairs of buses for our experiments, namely (101 $\leftrightarrow$ 201), (205 $\leftrightarrow$ 301), and (116 $\leftrightarrow$ 303), selected to represent each inter-zone transfer in the RTS-GMLC system.
The optimization is solved over a 24-hour horizon by sequentially solving~\eqref{eq:dcopf} and~\eqref{eq:full_obj}--\eqref{eq:full_validity}, using the three policies of Section~\ref{sec:optimization}. %which differ only in the validity region used to constrain the load shift, i.e.
% \begin{itemize}
%     \item \textbf{Iterative:} Load shifts constrained by $\mathcal{V}^{\mathrm{I}}$.
%     \item \textbf{Analytical:} Load shifts constrained by $\mathcal{V}^{\mathrm{A}}$.
%     \item \textbf{Unconstrained:} Load shifts constrained by only by the minimum and maximum shifting capacity of the load. 
% \end{itemize}
%The analytical and iterative policies solve identical optimization problems and differ only in the validity region used to constrain the load shift.
After optimization, the modified load profile is applied to the RTS-GMLC system, and the DC-OPF is re-solved for every hour, enabling a true ex-post comparison of \emph{predicted emissions savings} (i.e. the emissions savings expected based on the objective value of the load shifting problem) and \emph{realized emissions savings} (i.e. the emissions savings obtained after resolving the OPF with the updated load profile after shifting) relative to the no-load-shifting baseline.
%for buses 116 and 303. 
%The analytical and iterative policies solve identical optimization problems and differ only in the validity region used to constrain the load shift. Their performance is compared through ex post DC-OPF simulations using the realized system emissions.

Table~\ref{tab:annual_results} summarizes annual performance, reporting predicted and realized emissions reductions. Error is their difference relative to the predicted value. The unconstrained policy achieves the largest predicted reductions, but only 31--53\% of predicted savings materialize on re-simulation, with errors of 47.1--69.2\% across the three bus pairs. This renders its apparent gains largely unreliable, despite realizing larger absolute reductions than the validity-constrained policies.

% The analytical policy eliminates prediction error entirely, at the cost of reduced flexibility. It achieves 226.3, 231.0, and 290.1 kt of annual $CO_2$ reductions, which are much smaller savings than what the system can support. The iterative policy improves on the analytical approach by 14.1\%, 11.2\%, and 12.2\% across the three bus pairs, achieving annual emissions reductions of 258.2, 257.0, and 325.5~kt while maintaining prediction errors below 0.015\%. Moreover, it yields larger daily emissions reductions on more than 93\% of operating days, indicating that the benefit is systematic rather than confined to isolated conditions. On the remaining 3.5–6.3\% of days, the two methods produce identical results.

% The analytical policy eliminates prediction error entirely, at the cost of reduced flexibility, achieving much smaller savings than the system can support. The iterative policy improves on the analytical approach by 11--14\% across the three bus pairs, raising realized emissions reductions from 1.5--1.9\% to 1.7--2.2\% of total system emissions, while maintaining prediction errors below 0.015\%. As this reflects shifting only a single bus pair, coordinating additional flexible nodes under our multi-bus formulation could extend these gains system-wide. Moreover, it yields larger daily emissions reductions on more than 93\% of operating days, indicating that the benefit is systematic rather than confined to isolated conditions. On the remaining 3.5–6.3\% of days, the two methods produce identical results.

The analytical policy eliminates prediction error entirely, at the cost of reduced flexibility, achieving much smaller savings than the system can support. The iterative policy improves on the analytical approach by 11--14\% across the three bus pairs while maintaining prediction errors below 0.015\%. Moreover, it yields larger daily emissions reductions on more than 93\% of operating days, indicating that the benefit is systematic rather than confined to isolated conditions. On the remaining 3.5--6.3\% of days, the two methods produce identical results. In terms of total system emissions, the iterative policy realizes reductions of 1.7--2.2\%, up from 1.5--1.9\% for the analytical policy, reflecting emissions savings from shifting a single bus pair.

% The optimization with the iterative validity regions result in 325.5 Mkg of annual CO$_2$ reductions, compared to 290.1 Mkg with the analytical region, corresponding to a $12.2\%$ improvement. Moreover, the iterative policy outperforms the analytical policy on $347$ of $366$ days, indicating that the benefit is systematic rather than confined to isolated operating conditions. Importantly, both approaches maintain very low prediction error because the optimized load shifts remain inside their respective validity regions.

To understand the origin of these annual improvements, Figure~\ref{fig:case-study} illustrates a representative hour. The left panel shows the validity regions and optimal load shifts in the two-bus load space. The unconstrained optimum lies at the flexibility boundary, far outside both validity regions, explaining its large prediction error. The analytical optimum is confined to a narrow feasible region, achieving modest emissions reductions. The iterative optimum operates within the substantially larger region, enabling a more ambitious shift along the same direction. 

% The right panel confirms the key reliability property: Both validity-constrained policies achieve near-zero prediction error, while the unconstrained policy's predicted savings far exceed what is realized. This illustrates that enforcing validity regions as optimization constraints produces reliable carbon accounting, and that the iterative method does so without sacrificing the flexibility needed to achieve meaningful emissions reductions.

The right panel highlights the key reliability tradeoff. Both validity-constrained policies achieve near-zero prediction error, whereas the unconstrained policy substantially overestimates the realized emissions savings. In this hour, the iterative method achieves a larger realized emission reduction with a smaller load shift than the unconstrained optimization. % preserves this reliability while enabling larger emissions reductions through its expanded feasible region.

% Together, Table~\ref{tab:annual_results} and Figure~\ref{fig:case-study} demonstrate that the additional operating space recovered by the iterative validity analysis translates directly into improved carbon-aware decisions. Rather than merely enlarging the theoretical validity region, the proposed method enables systematically larger and equally reliable emissions reductions over a full year of system operation.

Together, Table~\ref{tab:annual_results} and Figure~\ref{fig:case-study} illustrate the tradeoff between flexibility and reliability. Unconstrained shifting achieves the largest savings but at the cost of frequent excessive shifting and inaccurate predictions. Analytical shifting predicts accurately but unnecessarily constrains shifting via an overly conservative validity region. The iterative method achieves both, recovering additional flexibility while preserving prediction accuracy.

% \begin{table*}[t]
% \centering
% \caption{Policy comparison across 150 operating hours (buses 116 and 303).
% Realized savings are obtained by re-solving the DC-OPF at the selected
% load shift. Mean $|\text{opt}|$ denotes the mean magnitude of the
% prescribed load shift.}
% \label{tab:policy_comparison}
% \begin{tabular}{lcccc}
% \toprule
%  & \multicolumn{2}{c}{Emissions savings (kg\,CO$_2$/h)} & & \\
% \cmidrule(lr){2-3}
% Policy & Predicted & Realized & $|\text{error}|$ & Mean $|\text{opt}|$ (MW) \\
% \midrule
% A: Unconstrained  & 93,138 & 20,669 & 57,034 & 300.0 \\
% B: Analytical     & 18,458 & 18,458 &      0 &  99.5 \\
% D: Iterative      & 20,296 & 20,296 &      0 & 105.2 \\
% \midrule
% \multicolumn{5}{l}{\textit{Solar hours (09:00--14:00), $n = 9$}} \\[2pt]
% B: Analytical     &  8,519 &  8,519 &      0 & --- \\
% D: Iterative      & 22,663 & 22,663 &      0 & --- \\
% \multicolumn{5}{l}{\textit{Non-solar hours, $n = 141$}} \\[2pt]
% B: Analytical     & 19,092 & 19,092 &      0 & --- \\
% D: Iterative      & 20,145 & 20,145 &      0 & --- \\
% \bottomrule
% \end{tabular}
% \end{table*}

\section{Conclusion}
Realizing the full potential of carbon-aware flexibility will require not only computing marginal carbon signals, but understanding the regions over which those signals can be trusted.
In this paper, we propose a framework to compute LMCE validity regions for multi-node load shifts that extend beyond the regions identified through simple LP (linear programming) sensitivity analysis. %and recovers the full set of shifts for which the carbon signal remains reliable. 
We then embed the LMCE validity regions as constraints in a spatio-temporal load-shifting optimization.
Given that the LMCE validity regions are the union of several polytopes and generally non-convex, we outer approximate them using their convex hull to obtain a convex optimization problem. 
%enabling emissions reductions that are larger than existing approaches while maintaining reliability. For this, 
Finally, we demonstrate the use of the LMCE validity regions in a year-long case study on the RTS-GMLC system. In this context, the present work yields three main findings:

% \begin{enumerate}

%     \item We show that scalar validity ranges are insufficient when characterizing simultaneous load shifts across multiple nodes. Instead, validity must be described through a multidimensional region whose shape reflects the coupling between nodes through shared generation and transmission constraints, and introduces a directional dependence that scalar ranges cannot capture.

%      \item We demonstrate that previous validity-range approaches can be overly conservative because changes in the optimization problem do not imply changes in the marginal carbon emission signal, especially during periods of high renewable generation. By identifying and extending across these regions, the proposed method recovers a larger validity region. Embedded as constraints in a spatio-temporal load shifting optimization, these larger regions yield 11-14\% greater annual emissions reductions while maintaining negligible prediction errors below 0.015\%.

% \end{enumerate}

First, we demonstrate that our iterative approach provides substantial benefits over analytical methods that define the LMCE validity regions solely based on LP analysis. Analytical methods can be overly conservative because basis changes in the OPF solution do not necessarily imply changes in the marginal carbon signal. Importantly, this effect is particularly significant during periods of high renewable generation, when load shifting is most likely to happen.

Second, we demonstrate that the proposed validity regions %we show that scalar validity ranges are insufficient when characterizing simultaneous load shifts across multiple nodes. Validity must instead be described through a 
accurately describe the multidimensional load shifting region whose shape reflects the coupling between nodes through shared generation and transmission constraints. These couplings introduce a directional dependence that scalar LMCE validity ranges derived for load changes at individual nodes cannot capture.

Third, we show that validity-constrained load shifting with our proposed iterative LMCE validity regions achieve 11–14\% greater annual emissions reductions compared to the analytical region, while significantly reducing prediction errors and excessive shifting compared with unconstrained load optimization. The inaccuracy introduced by using the convex hull outer approximation to represent the validity region is very small, accounting for only 0.015\% of total predicted emissions savings. 
%Embedded as constraints in a spatio-temporal load-shifting optimization, these larger regions yield 11–14\% greater annual emissions reductions while maintaining negligible prediction error.

These findings have important implications for carbon-aware demand flexibility. The practical value of LMCE-guided load shifting depends critically on knowing how far loads can 
shift while maintaining accuracy of the predicted emissions reductions. Accurately characterizing this region in both \emph{shape} and \emph{size} is what enables validity-constrained load shifting to be simultaneously reliable and effective. More broadly, these results suggest LMCEs may be more robust than scalar, basis-preserving analysis implies, though this evidence is limited to one 73-bus system and two-bus shifts, and whether it holds at larger scale remains open.

Several limitations point toward future work. Although the framework supports arbitrary flexible-node sets, the case study considers only two-bus shifts on a 73-bus system. Scaling to larger networks and to higher-dimensional shifts remains untested, and would increase the iterative procedure's cost, since each neighboring basis region requires an additional OPF solve. Embedding $\mathcal{V}^I$ as a constraint also requires its convex hull, an outer approximation with no bound on the gap. Since the objective is linear, an exact per-polytope formulation could avoid this approximation. Future work could explore this alongside other representations, e.g. integer programming and SOS1 constraints. Validity regions are also computed independently per hour under a fixed shift capacity and a fixed step size and tolerance, and the DC-OPF formulation neglects reactive power, voltage, unit-commitment, and ramping or storage coupling across hours, all of which may tighten validity regions in practice and warrant sensitivity analysis.  Extending to AC or security-constrained OPF, and to stochastic formulations under forecast uncertainty, are natural next steps. We view this work as providing insight into when LMCE-based signals can be trusted, rather than a deployment-ready mechanism, as there remain practical hurdles to real-time deployment.

\bibliographystyle{ieeetr}
\bibliography{refs1}

\end{document}

%% file: hicss-packages.tex
\usepackage[letterpaper]{geometry}
\usepackage{hicss}
\usepackage{times}
\usepackage[none]{hyphenat}
\usepackage{url}
\usepackage{latexsym}
\usepackage{minted}
\usepackage{indentfirst}
\usepackage{graphicx}
\graphicspath{{images/}}